\documentclass[prx,preprintnumbers,twocolumn,superscriptaddress,nofootinbib]{revtex4-2}

\usepackage{ulem} 
\expandafter\let\csname equation*\endcsname\relax
\expandafter\let\csname endequation*\endcsname\relax   
\usepackage{euscript}
\usepackage{hyperref}
\usepackage{mathtools}
\usepackage{cases}
\usepackage{graphicx}
\usepackage{amsmath}
\usepackage{amssymb}
\usepackage{amsthm}
\usepackage{bbm}
\newcommand{\NC}{\mathcal{N}}
\usepackage{microtype}
\usepackage{xurl}
\hypersetup{breaklinks=true}
\newcommand{\beq}{\begin{equation}}
	\newcommand{\eeq}{\end{equation}}
\newcommand{\bqa}{\begin{eqnarray}}
	\newcommand{\eqa}{\end{eqnarray}}

\usepackage[utf8]{inputenc}
\usepackage{amsmath}
\usepackage{amsfonts}
\usepackage{amssymb}
\usepackage{graphicx}
\usepackage{physics}
\usepackage{color}
\usepackage{dsfont}
\usepackage{euscript}

\newcommand{\obs}[1][2]{\bm{\mathbf{Obs}}({1},{2})} 

\newtheorem{corollary}{Corollary}
\newtheorem{theorem}{Theorem}

\newtheorem{lemma}{Lemma}

\begin{document}
	\title{Exact Robustness of Transformation Contextuality in Multiqubit Pauli Scenarios}
\author{Shabnam Sadat Seyed Ghalichi}
\affiliation{Korteweg–de Vries Institute for Mathematics, University of Amsterdam, Amsterdam, The Netherlands}
\author{Seyed Arash Ghoreishi}

\affiliation{Institute of Physics, Slovak Academy of Sciences, Dubravska cesta 9, Bratislava 845 11, Slovakia}
	
\begin{abstract}
We determine the exact robustness of
transformation contextuality in a family of
$n$-qubit prepare--transform--measure experiments
with Pauli preparations, binary Pauli measurements,
and four transformations generated by a fixed
nonidentity Pauli operator $A$.
A common noise channel scales the anticommuting
and nonidentity commuting Pauli components
by $\alpha$ and $\beta$, respectively.
Throughout the physical parameter region,
the complete behavior is noncontextual if and
only if $|\alpha|\leq1/2$, and its generalized
robustness is
$\max\{0,(2|\alpha|-1)/3\}$.
These dimension-independent results follow
by matching an analytic noncontextuality
bound with explicit ontological models
that also preserve the one-step preparation
and effect action relations.
Although generalized robustness allows arbitrary
admissible behavior noise, its optimum is
attained by a common physical auxiliary channel.
For the single-qubit stabilizer experiment,
the exact depolarizing threshold is $1/2$,
while the ideal behavior has generalized
robustness $1/3$, attained by a common
phase-flip mixture with noise probability
$1/4$.
\end{abstract}

	\maketitle
\section{Introduction}
\label{sec:introduction}

Understanding which features of quantum phenomena
resist a classical explanation is a central question
in the foundations of physics. While classical
probabilistic descriptions are formulated in terms
of underlying properties and their statistical
evolution, quantum theory predicts operational
statistics that cannot always be reproduced by
models satisfying the corresponding classical
assumptions. Several notions of nonclassicality
capture different aspects of this departure from
classical physics, including entanglement \cite{Horodecki2009},
Einstein--Podolsky--Rosen steering \cite{Uola2020,Wiseman2007}, Bell
nonlocality \cite{Brunner2014}, and contextuality
\cite{Spekkens2005}.
These notions differ in the assumptions imposed
on classical explanations and in the experimental
scenarios in which they can be tested. Understanding
their relationships and identifying the conditions
under which quantum phenomena admit a classical
description remain important questions in quantum
foundations.

The significance of quantum nonclassicality
extends beyond foundational questions to its
role as a resource for quantum information
processing. Bell nonlocality, for example,
underlies device-independent protocols in which
observed correlations can certify relevant
properties without requiring a detailed
characterization of the internal operation
of the devices. Important applications include
device-independent quantum key distribution
\cite{Ghoreishi2025Review} and certified
quantum random-number generation
\cite{Liu2018DIQRNG}.
Generalized contextuality has likewise been
connected to quantum advantages in information
processing tasks such as parity-oblivious
multiplexing \cite{Spekkens2009}, quantum
state discrimination \cite{SchmidSpekkens2018,Flatt2022,Flatt2026,Namkung2026},
and conclusive exclusion \cite{Ying2025}.
Recent developments have also demonstrated
how noncontextuality inequalities can be
used for entanglement certification
\cite{Zhang2026Entanglement}.
These connections motivate not only identifying
nonclassicality in a given operational scenario,
but also quantifying its strength and robustness
against noise.

To make the distinction between classical and
nonclassical behavior precise, we adopt the
framework of generalized noncontextuality,
in which operationally equivalent procedures
must have identical representations in an
ontological model \cite{Spekkens2005}.
For finite prepare-and-measure scenarios, this
principle leads to experimentally testable
noncontextuality inequalities constraining
the allowed operational statistics
\cite{Schmid2018,Selby2024}.
However, quantum experiments need not be
restricted to preparations followed directly
by measurements. When transformations are
introduced between these two stages, their
ontological representations must also respect
the corresponding operational identities.
This additional structure can reveal contextuality
even when the associated prepare-and-measure
fragment admits a noncontextual description.
The single-qubit stabilizer subtheory provides
an important example: Pauli preparations and
measurements admit a noncontextual model \cite{WallmanBartlett2012},
whereas the inclusion of suitable Clifford
transformations reveals contextuality
\cite{Lillystone2019}.

Schmid et al.~\cite{Schmid2026} developed a
systematic method for deriving noncontextuality
inequalities in prepare--transform--measure
(PTM) experiments.
They applied it to a single-qubit stabilizer
fragment with Pauli preparations and
measurements and four transformations:
the identity, the Pauli $Z$ gate, the phase
gate, and its inverse.
This application yielded a noise-robust
noncontextuality inequality for the fragment.

Robustness measures quantify contextuality
\cite{Duarte2018,Takagi2019}, with values that
depend on the noise model \cite{Rossi2023Dephasing,Fonseca2025}
and on the available operational procedures
\cite{BozzettoHance2026}.
Numerical studies of prepare-and-measure
experiments also distinguish the prevalence
of contextuality from its quantitative strength
\cite{Rossi2026Typicality}. Generalized contextuality has also been used to monitor
the loss of nonclassicality under decoherence in a
superconducting-qubit experiment~\cite{Aloy2026Decoherence}.

Here we establish an exact robustness
characterization for a family of PTM
experiments on an arbitrary number of qubits.
The experiments use normalized Pauli
eigenspace projectors as preparations,
individual binary Pauli measurements,
and four unitary channels generated by
a quarter turn about a fixed nonidentity
Pauli operator.
A common noise channel acts after each
ideal transformation and separately scales
the commuting and anticommuting nonidentity
Pauli components.
Throughout the physical parameter region,
we determine exactly when the complete
behavior admits a noncontextual model
respecting the specified linear operational
identities, and obtain a closed expression
for its generalized robustness.
The criterion and robustness value depend
only on the magnitude of the scaling of
the anticommuting components, with the
same formulas holding for every number
of qubits.

The proofs match an analytic eight-event
bound with a single family of explicit
stochastic models reproducing the complete
behaviors.
These models also preserve the declared
one-step preparation and effect action
relations of the noisy channels.
Although the generalized robustness allows
arbitrary auxiliary behaviors satisfying
the fixed operational identities, its
optimum throughout the physical noise
family is attained by a common physical auxiliary
channel.

The single-qubit fragment analyzed by
Schmid et al.~\cite{Schmid2026} follows
as a special case.
For this experiment, we obtain the exact
depolarizing threshold $1/2$ and ideal
generalized robustness $1/3$, with the
corresponding optimal noise probability
$1/4$ attained by a common phase-flip
channel.
Our contribution for this previously
studied experiment is an exact robustness
characterization with explicit models
and optimal physical noise, obtained
as a specialization of the general result.
Our analysis concerns a single transformation
between preparation and measurement.
Broader frameworks address general instrument
structures and sequential compositions
\cite{Schmid2024Structure,Soltani2025,Yianni2026}.

The remainder of the paper is organized
as follows.
Section~\ref{sec:framework} introduces
the operational and ontological framework
and defines the robustness measures.
Section~\ref{sec:stabilizer} specifies
the general Pauli-generated PTM experiments,
introduces the physical two-parameter noise
family, and establishes the relevant
noncontextuality bound.
Section~\ref{sec:noncontextual-construction}
provides an explicit ontological construction.
Section~\ref{sec:exact-robustness} determines
the exact noncontextuality region,
the generalized robustness, and its optimal
physical realization.
Section~\ref{sec:single-qubit-example}
discusses the single-qubit stabilizer
experiment as a special case.
Finally, Sec.~\ref{sec:conclusion}
summarizes the results and discusses
their scope.

\section{Operational and Ontological Framework}
\label{sec:framework}

We consider a finite prepare--transform--measure
(PTM) experiment with preparation labels $s$,
transformation labels $t$, measurement labels $y$,
and measurement outcomes $b$.
A behavior $p$ is the complete table of
conditional probabilities $p(b|s,t,y)$.
For a quantum realization, a state $\rho_s$
undergoes a completely positive trace-preserving
map $\Phi_t$ before a measurement with POVM
effects $E_{b|y}$. The probabilities are
\begin{equation}
p(b|s,t,y)
=
\Tr\!\left[E_{b|y}\Phi_t(\rho_s)\right].
\label{eq:ptm}
\end{equation}
An ontological model associates each preparation
with a distribution $\mu_s(\lambda)$ over ontic
states $\lambda\in\Lambda$, each transformation
with a stochastic kernel
$\Gamma_t(\lambda'|\lambda)$, and each measurement
event with a response function $\xi_{b|y}(\lambda)$.
All three objects are nonnegative and normalized,
and must reproduce the operational statistics
according to
\begin{equation}
p(b|s,t,y)
=
\sum_{\lambda,\lambda'}
\xi_{b|y}(\lambda')
\Gamma_t(\lambda'|\lambda)
\mu_s(\lambda).
\label{eq:ontological-model}
\end{equation}

Generalized noncontextuality requires operationally
equivalent procedures, those indistinguishable
by the allowed tests, to have the same
ontological representation, including when
procedures are classically randomized
\cite{Spekkens2005}.
In particular, linear identities among the
specified preparations, transformations, and
measurement effects must be respected by
$\mu_s$, $\Gamma_t$, and $\xi_{b|y}$, respectively.
For fixed procedure labels and linear operational
identities, let $\mathcal B$ denote the set of
normalized, nonnegative behaviors satisfying
those identities. We denote by
$\NC\subseteq\mathcal B$ the behaviors
admitting a corresponding noncontextual
ontological model.
Both sets consist of complete probability
tables, and the defining operational identities
remain fixed throughout the behavior-level
robustness optimizations.

This behavior-level definition imposes no
separate identities for the action of a
transformation on a named preparation or effect,
nor for compositions of multiple transformations.
Nevertheless, the explicit models constructed
later will also satisfy the declared one-step
preparation and effect action relations.

We quantify robustness along a fixed
depolarizing direction and against
arbitrary admissible behavior noise.

For the complete ideal quantum behavior
$p_Q$ specified in Sec.~\ref{sec:stabilizer},
depolarizing noise replaces each ideal
channel $\tau_t$ by
$\Phi_t^{(\eta)}=\mathcal D_\eta\circ\tau_t$,
where
$\mathcal D_\eta(\rho)
=(1-\eta)\rho+\eta I_d/d$,
$d$ is the Hilbert-space dimension,
$I_d$ is the identity operator,
and $0\leq\eta\leq1$.
For the binary Pauli measurements used
below, the corresponding complete
behavior is
$p_\eta=(1-\eta)p_Q+\eta u$,
with $u(b|s,t,y)=1/2$.
The depolarizing threshold is
\begin{equation}
\eta_{\mathrm{dep}}
=
\inf\left\{
\eta\in[0,1]:p_\eta\in\NC
\right\}.
\label{eq:depolarizing-threshold}
\end{equation}

For any complete behavior $p\in\mathcal B$,
its generalized robustness is
\begin{equation}
R_g(p)
=
\inf\left\{
r\geq0:\ \exists q\in\mathcal B,\quad
\frac{p+rq}{1+r}\in\NC
\right\}.
\label{eq:generalized-robustness}
\end{equation}
Here $p$ is fixed during the optimization,
while the auxiliary behavior $q$ ranges
over all of $\mathcal B$.
The mixture is formed entry by entry over
the complete probability tables, with the
procedure labels and defining linear
operational identities held fixed.
The auxiliary behavior need not admit
a quantum realization or be noncontextual.
The parameter $r$ is the noise-to-signal
ratio, and its associated mixing
probability is $\gamma=r/(1+r)$.

We establish the exact robustness results
by combining noncontextuality-witness
lower bounds with explicit ontological
constructions \cite{Schmid2026,Selby2024,Takagi2019}.

\section{Pauli-Generated PTM Experiments}
\label{sec:stabilizer}

Consider an $n$-qubit system, with $n\geq1$,
Hilbert space $\mathcal H=(\mathbb C^2)^{\otimes n}$,
and dimension $d=2^n$.
Let $I_d$ denote the identity operator on
$\mathcal H$, and define the sets of Hermitian
Pauli strings
\begin{equation}
\mathcal P_n=\{I_2,X,Y,Z\}^{\otimes n},
\qquad
\mathcal P_n^\times
=\mathcal P_n\setminus\{I_d\},
\label{eq:pauli-strings}
\end{equation}
where $X,Y,Z$ are the usual single-qubit
Pauli matrices.

For every $P,Q\in\mathcal P_n^\times$ and
$a,b\in\{-1,+1\}$, the preparation states
and measurement effects are
\begin{equation}
\rho_{P,a}=\frac{I_d+aP}{d},
\qquad
E_{b|Q}=\frac{I_d+bQ}{2}.
\label{eq:pauli-preparations}
\end{equation}
Each preparation is the maximally mixed state
on the $a$-eigenspace of $P$, and each $Q$
labels an individual binary measurement.
The preparation and effect families both
span the real vector space of Hermitian
operators on $\mathcal H$.
The general labels of
Sec.~\ref{sec:framework} are therefore
$s=(P,a)$ and $y=Q$.

Fix one generator $A\in\mathcal P_n^\times$
and define
$V_A=\exp(-i\pi A/4)$.
Between preparation and measurement, we allow
one of the four unitary channels
$\tau_t(\rho)=U_t\rho U_t^\dagger$, where
\begin{equation}
U_t\in\{I_d,A,V_A,V_A^\dagger\}.
\label{eq:stabilizer-transformations}
\end{equation}
In particular, $\tau_I=\operatorname{id}$,
where $\operatorname{id}$ denotes the identity
channel. Each choice of $n$ and $A$ specifies
one PTM experiment.

These procedures define the complete ideal
quantum behavior
\begin{equation}
p_Q^{(n,A)}(b|P,a,t,Q)
=
\Tr\!\left[
E_{b|Q}\tau_t(\rho_{P,a})
\right].
\label{eq:ideal-quantum-behavior}
\end{equation}
The table contains the probabilities for
every named preparation, transformation,
measurement, and outcome.
For a fixed experiment, we abbreviate
$p_Q=p_Q^{(n,A)}$, consistently with
Sec.~\ref{sec:framework}.
The subscript in $p_Q$ denotes the quantum
realization, while the argument $Q$ identifies
the measured Pauli observable. 

\noindent The preparations and effects satisfy
\begin{equation}
\frac{\rho_{P,+}+\rho_{P,-}}{2}
=\frac{I_d}{d},
\qquad
E_{+|Q}+E_{-|Q}=I_d,
\label{eq:preparation-effect-identities}
\end{equation}
for every $P,Q\in\mathcal P_n^\times$.
Thus all preparation pairs define the same
maximally mixed ensemble, and each measurement
is normalized.
Since the Pauli operators form a basis of
the Hermitian operator space, differences
between these pair sums generate all homogeneous
linear identities within the preparation and
effect families.

The four transformations satisfy
\begin{equation}
\tau_I+\tau_A
=
\tau_{V_A}+\tau_{V_A^\dagger}.
\label{eq:transformation-identity}
\end{equation}
This follows directly from
$V_A=(I_d-iA)/\sqrt2$.
Operationally, the two equally weighted
mixtures of channels in
Eq.~\eqref{eq:transformation-identity}
are indistinguishable.
The four channels have a three-dimensional
real linear span, so this is their only
independent homogeneous linear relation.

For each fixed $n$ and $A$, the set
$\mathcal B$ introduced in
Sec.~\ref{sec:framework} consists of normalized,
nonnegative complete probability tables
satisfying these identities in the corresponding
preparation, transformation, and measurement
arguments.
The effect identities are already enforced
by measurement normalization.

A behavior belongs to $\NC$ if it admits
an ontological model of the form
Eq.~\eqref{eq:ontological-model} whose
representations additionally satisfy
\begin{equation}
\begin{aligned}
\frac{\mu_{P,+}+\mu_{P,-}}{2}
&=\mu_*, \quad 
\xi_{+|Q}+\xi_{-|Q}
=1,
\\
\Gamma_I+\Gamma_A
&=\Gamma_{V_A}+\Gamma_{V_A^\dagger},
\end{aligned}
\label{eq:ontic-identities}
\end{equation}
for every $P,Q\in\mathcal P_n^\times$,
where $\mu_*$ is a common normalized
distribution.
These equalities hold pointwise on the
appropriate ontic arguments.
Together with positivity, normalization,
and reproduction of the complete behavior,
they specify the noncontextual models
considered below.

We now introduce a common noise map that
acts separately on the Pauli components
commuting and anticommuting with $A$.
The nonidentity Pauli strings form the
disjoint sets
\begin{equation}
\begin{aligned}
\mathcal P_A^{\mathrm c}
&=\{P\in\mathcal P_n^\times:AP=PA\},\\
\mathcal P_A^{\mathrm a}
&=\{P\in\mathcal P_n^\times:AP=-PA\},
\end{aligned}
\label{eq:pauli-sectors}
\end{equation}
where the superscripts $\mathrm c$ and
$\mathrm a$ denote commuting and anticommuting,
respectively.

For real parameters $\alpha$ and $\beta$,
define the linear map $\Phi_{\alpha,\beta}$
by its action on the Pauli basis:
\begin{equation}
\begin{gathered}
\Phi_{\alpha,\beta}(I_d)=I_d,\\
\Phi_{\alpha,\beta}(P)=
\begin{cases}
\alpha P,&P\in\mathcal P_A^{\mathrm a},\\
\beta P,&P\in\mathcal P_A^{\mathrm c}.
\end{cases}
\end{gathered}
\label{eq:two-sector-map}
\end{equation}
Thus $\alpha$ scales the anticommuting
components, while $\beta$ scales the
nonidentity commuting components.
The map is unital and trace preserving.
We restrict to parameters for which it is
also completely positive; their allowed
region is determined below.

The same noise channel is applied after
each ideal transformation:
\begin{equation}
\Phi_t^{(\alpha,\beta)}
=
\Phi_{\alpha,\beta}\circ\tau_t.
\label{eq:two-sector-transformations}
\end{equation}
The resulting complete behavior is
\begin{equation}
\begin{aligned}
&p_{\alpha,\beta}^{(n,A)}(b|P,a,t,Q)\\
&\qquad=
\Tr\!\left[
E_{b|Q}\,
\Phi_t^{(\alpha,\beta)}(\rho_{P,a})
\right].
\end{aligned}
\label{eq:two-sector-behavior}
\end{equation}
For fixed $n$ and $A$, we abbreviate
$p_{\alpha,\beta}=p_{\alpha,\beta}^{(n,A)}$.
The ideal behavior is recovered at
$\alpha=\beta=1$, since
$\Phi_{1,1}=\operatorname{id}$ and hence
$p_{1,1}=p_Q$.

To determine the physical parameter region,
let
$\mathcal D_1(O)=\Tr(O)I_d/d$
denote the completely depolarizing channel.
The map in Eq.~\eqref{eq:two-sector-map}
can be written as
\begin{equation}
\begin{aligned}
\Phi_{\alpha,\beta}
={}&
\frac{\beta+\alpha}{2}\operatorname{id}
+
\frac{\beta-\alpha}{2}\tau_A\\
&+(1-\beta)\mathcal D_1.
\end{aligned}
\label{eq:two-sector-decomposition}
\end{equation}
This is a linear decomposition; its three
coefficients need not be nonnegative.

Using the Pauli-twirl identity
$\mathcal D_1(O)=d^{-2}\sum_{P\in\mathcal P_n}POP$,
we obtain
\begin{equation}
\Phi_{\alpha,\beta}(O)
=
\sum_{P\in\mathcal P_n}w_P\,POP,
\label{eq:two-sector-pauli-representation}
\end{equation}
where
\begin{equation}
w_P=
\begin{cases}
\displaystyle
\frac{\beta+\alpha}{2}
+\frac{1-\beta}{d^2},
& P=I_d,\\[2mm]
\displaystyle
\frac{\beta-\alpha}{2}
+\frac{1-\beta}{d^2},
& P=A,\\[2mm]
\displaystyle
\frac{1-\beta}{d^2},
& P\notin\{I_d,A\}.
\end{cases}
\label{eq:pauli-channel-weights}
\end{equation}
These weights sum to one and are the
eigenvalues of the normalized Choi operator
in the orthonormal maximally entangled
Pauli basis.
Consequently, $\Phi_{\alpha,\beta}$ is
completely positive if and only if
$w_P\geq0$ for every $P$.
Since trace preservation is already
satisfied, its exact CPTP region is
\begin{equation}
\begin{gathered}
-\frac{2}{d^2-2}\leq\beta\leq1,\\
|\alpha|
\leq
\frac{2+(d^2-2)\beta}{d^2}.
\end{gathered}
\label{eq:physical-parameter-region}
\end{equation}
Throughout the following analysis,
$(\alpha,\beta)$ is restricted to this region.

Choose two Pauli strings
$B,C\in\mathcal P_A^{\mathrm a}$,
oriented so that $C=-iAB$.
Such a choice exists for every nonidentity
generator $A$.
The ideal transformations satisfy
$\tau_A(B)=-B$, $\tau_A(C)=-C$,
$\tau_{V_A}(B)=C$, and
$\tau_{V_A}(C)=-B$.

We select the following eight events:
\begin{align}
\mathcal E_8=\{&
(B_+,I,B_+),(B_-,A,B_+),\nonumber\\
&(C_+,V_A,B_-),(C_-,V_A^\dagger,B_-),\nonumber\\
&(C_+,I,C_+),(C_-,A,C_+),\nonumber\\
&(B_+,V_A^\dagger,C_-),(B_-,V_A,C_-)\}.
\label{eq:eight-events}
\end{align}
Here $P_a$ abbreviates the label $(P,a)$.
Each triple specifies a preparation,
a transformation, and a desired measurement
outcome. For $e=(P_a,t,Q_b)$, we write
$p(e)=p(b|P,a,t,Q)$.

The probabilities of these eight events belong to
different experimental settings and need not sum to one.
We define the witness associated with $\mathcal E_8$
as the functional
$F_{\mathcal E_8}:\mathcal B\to\mathbb R$ given by
\begin{equation}
F_{\mathcal E_8}(p)
:=
\sum_{e\in\mathcal E_8}p(e).
\label{eq:eight-event-functional}
\end{equation}
Here $p\in\mathcal B$ denotes the complete behavior,
while $\mathcal E_8$ specifies the eight events whose
probabilities enter the witness.
The operational scenario and its defining identities
remain those of the complete experiment.

\begin{lemma}
\label{lem:eight-event-bound}
Every noncontextual behavior $p\in\NC$ in the
considered PTM scenario satisfies
\begin{equation}
2\leq F_{\mathcal E_8}(p)\leq6.
\label{eq:noncontextualbound}
\end{equation}
\end{lemma}

\begin{proof}
Both bounds are established in
Appendix~\ref{app:noncontextual-bound}
using positivity, normalization, and the
ontological identities in
Eq.~\eqref{eq:ontic-identities}.
\end{proof}

The bound in Eq.~\eqref{eq:noncontextualbound}
is a necessary condition for a complete behavior
$p\in\mathcal B$ to admit a noncontextual
ontological representation.
Although the witness involves only the eight events
in Eq.~\eqref{eq:eight-events}, a violation,
either $F_{\mathcal E_8}(p)<2$ or
$F_{\mathcal E_8}(p)>6$, certifies the contextuality
of the complete behavior $p$.
Satisfying $2\leq F_{\mathcal E_8}(p)\leq6$
does not, by itself, establish the existence of
a noncontextual ontological representation.

For the physical family
$p_{\alpha,\beta}$, every selected event
has probability $(1+\alpha)/2$.
Consequently,
\begin{equation}
F_{\mathcal E_8}
\bigl(p_{\alpha,\beta}\bigr)
=
4+4\alpha.
\label{eq:two-sector-eight-event-value}
\end{equation}
This value depends only on the
anticommuting-sector parameter, since
all selected preparations and measurement
directions belong to $\mathcal P_A^{\mathrm a}$.
In particular, the ideal behavior satisfies
\begin{equation}
F_{\mathcal E_8}
\bigl(p_Q\bigr)=8.
\label{eq:ideal-eight-event-value}
\end{equation}

\section{Noncontextual Construction}
\label{sec:noncontextual-construction}

We first construct a common ontological
representation of all named preparations
and measurements.
The anticommuting Pauli strings form
$d^2/4$ pairs $(B_j,C_j)$, oriented so that
$C_j=-iAB_j$.
Index these pairs by
$j\in\mathbb F_2^{2n-2}$, choosing
$(B_0,C_0)=(B,C)$ for the pair used in
the eight-event test.
Index the $d^2/2-1$ nonidentity commuting
strings as $D_\ell$, with
$\ell\in\mathbb F_2^{2n-1}\setminus\{0\}$.
Here $\mathbb F_2=\{0,1\}$, with arithmetic
modulo two, and each indexing is a fixed
bijection.

The construction is guided by two objectives:
reproducing the Pauli prepare-and-measure statistics
and representing the transformation action on the
two Pauli sectors.
To reproduce the prepare-and-measure statistics,
we seek sign-valued functions with zero
uniform means and pairwise orthogonality, mirroring
the trace identities of the nonidentity Pauli
operators.
To accommodate the transformation action, we exploit
the fact that all anticommuting pairs $(B_j,C_j)$
undergo the same signed rotation, while the
commuting directions remain invariant under the
ideal transformations.
This motivates the introduction of two common signs
$x$ and $y$ for the anticommuting pairs.
Binary characters of an additional variable $c$
distinguish the different pairs, while characters
of a separate variable $h$ represent the commuting
directions.
These character functions provide the required
orthogonality, while the separation of the ontic
variables allows the two sector scalings $\alpha$
and $\beta$ to be implemented through separate
stochastic kernels.

Choose the ontic state space
\begin{equation}
\Lambda
=
\{-1,+1\}^2
\times\mathbb F_2^{2n-2}
\times\mathbb F_2^{2n-1},
\label{eq:general-ontic-space}
\end{equation}
and write $\lambda=(x,y,c,h)$.
Its cardinality is
$N:=|\Lambda|=2^{4n-1}=d^4/2$. This is the cardinality of the explicit realization
constructed here; no minimality claim is made.
For $n=1$, the set $\mathbb F_2^0$
contains one element, the empty vector.

Define the response values
\begin{equation}
\begin{aligned}
v_{B_j}(\lambda)
&=x(-1)^{j\cdot c},\\
v_{C_j}(\lambda)
&=y(-1)^{j\cdot c},\\
v_{D_\ell}(\lambda)
&=(-1)^{\ell\cdot h},
\end{aligned}
\label{eq:general-pauli-values}
\end{equation}
where the dot products are evaluated
modulo two.
Every $v_P$ takes values in $\{-1,+1\}$.
Averaging uniformly over $\Lambda$ gives
\begin{equation}
\begin{aligned}
\frac1N\sum_{\lambda\in\Lambda}v_P(\lambda)
&=0,\\
\frac1N\sum_{\lambda\in\Lambda}
v_P(\lambda)v_Q(\lambda)
&=\delta_{PQ}.
\end{aligned}
\label{eq:pauli-value-moments}
\end{equation}
These identities follow from the binary-character
relation
\[
\frac{1}{2^k}
\sum_{u\in\mathbb F_2^k}
(-1)^{z\cdot u}
=
\delta_{z,0},
\qquad z\in\mathbb F_2^k.
\]
Indeed, products of two characters have the form
$(-1)^{(j+j')\cdot c}$ or
$(-1)^{(\ell+\ell')\cdot h}$, whose uniform averages
vanish unless the corresponding indices coincide.
Products involving different Pauli families have
zero average because they contain an independent,
unbiased sign $x$ or $y$.
The same sign averages give zero means for the
$B_j$ and $C_j$ responses, while $\ell\neq0$
ensures zero means for the $D_\ell$ responses.

The preparation distributions and
measurement response functions are
\begin{equation}
\begin{aligned}
\mu_{P,a}(\lambda)
&=\frac1N[1+a\,v_P(\lambda)],\\
\xi_{b|Q}(\lambda)
&=\frac12[1+b\,v_Q(\lambda)].
\end{aligned}
\label{eq:pm-ontological-model}
\end{equation}
They are nonnegative and normalized.
Moreover,
$\mu_{P,+}+\mu_{P,-}=2u_\Lambda$
and
$\xi_{+|Q}+\xi_{-|Q}=1$,
where $u_\Lambda(\lambda)=1/N$.
Thus they preserve the preparation and
effect identities in
Eq.~\eqref{eq:ontic-identities}.

Using Eq.~\eqref{eq:pauli-value-moments},
we obtain
\begin{equation}
\begin{aligned}
\sum_{\lambda\in\Lambda}
\xi_{b|Q}(\lambda)\mu_{P,a}(\lambda)
&=\frac{1+ab\,\delta_{PQ}}2\\
&=\Tr[E_{b|Q}\rho_{P,a}].
\end{aligned}
\label{eq:pm-probabilities}
\end{equation}
The model therefore reproduces the complete
Pauli prepare-and-measure statistics.

The ontological representation of the noisy
transformations must reproduce the two distinct
sector scalings introduced in
Eq.~\eqref{eq:two-sector-map}.
In the anticommuting sector, the ideal signed
permutations must be accompanied by a scaling
of the corresponding response expectations by
$\alpha$.
In the commuting sector, the ideal transformations
act trivially, while the response expectations
must be scaled by $\beta$.
This motivates the introduction of two separate
stochastic kernels.

To represent the noisy transformations in
Eq.~\eqref{eq:two-sector-transformations},
we first define four signed permutations
of the pair $(x,y)$:
\begin{equation}
\begin{aligned}
g_I(x,y)&=(x,y),&
g_A(x,y)&=(-x,-y),\\
g_{V_A}(x,y)&=(-y,x),&
g_{V_A^\dagger}(x,y)&=(y,-x).
\end{aligned}
\label{eq:ontic-signed-permutations}
\end{equation}
Write $g_t=(g_t^x,g_t^y)$ for the two coordinate
functions of these signed permutations.
The anticommuting responses in
Eq.~\eqref{eq:general-pauli-values}
depend on the sign variables through either $x$ or $y$.
We therefore seek a kernel whose output signs,
conditioned on the input pair $(x,y)$, have means
$\alpha g_t^x(x,y)$ and $\alpha g_t^y(x,y)$.
A probability distribution on two binary signs
is determined by their two means and their product
moment. For this construction, we choose the
conditional product moment to vanish, giving
\begin{equation}
\begin{aligned}
&K_t^{(\alpha)}(x',y'|x,y)\\
&\quad=
\frac14\left[
1+\alpha\left(
x'g_t^x(x,y)+y'g_t^y(x,y)
\right)
\right].
\end{aligned}
\label{eq:rotating-sector-kernel}
\end{equation}
Indeed, for every fixed input $(x,y)$,
\[
\begin{aligned}
\sum_{x',y'}x'K_t^{(\alpha)}(x',y'|x,y)
&=\alpha g_t^x(x,y),\\
\sum_{x',y'}y'K_t^{(\alpha)}(x',y'|x,y)
&=\alpha g_t^y(x,y),\\
\sum_{x',y'}x'y'K_t^{(\alpha)}(x',y'|x,y)
&=0.
\end{aligned}
\]
This choice also makes the transformation identity
follow from the corresponding relation among the
signed permutations, as verified below.

For the commuting sector, the ideal transformations
leave every response direction invariant, while
the noise must multiply each nonconstant character
of $h$ by $\beta$.
Uniform averaging preserves the constant character
and annihilates all nonconstant characters.
Accordingly, we define
\begin{equation}
L_\beta(h'|h)
=
\beta\delta_{h'h}
+\frac{2(1-\beta)}{d^2}.
\label{eq:commuting-sector-kernel}
\end{equation}
Here the Kronecker delta equals one when its
arguments coincide and zero otherwise, and
$2/d^2$ is the uniform probability on
$\mathbb F_2^{2n-1}$.
For every nonzero $\ell$, character orthogonality
gives
\[
\sum_{h'}
(-1)^{\ell\cdot h'}L_\beta(h'|h)
=
\beta(-1)^{\ell\cdot h}.
\]
Thus this kernel implements the required scaling
of every commuting response.
Its nonnegativity over the allowed parameter range
is checked below.

For $\lambda=(x,y,c,h)$ and
$\lambda'=(x',y',c',h')$, set
\begin{equation}
\begin{aligned}
&\Gamma_t^{(\alpha,\beta)}(\lambda'|\lambda)\\
&\quad=
K_t^{(\alpha)}(x',y'|x,y)\,
\delta_{c'c}\,
L_\beta(h'|h).
\end{aligned}
\label{eq:two-parameter-kernels}
\end{equation}
Preserving $c$ keeps the character factors of each
anticommuting pair unchanged.
The kernel $K_t^{(\alpha)}$ then supplies the
common scaled signed-coordinate means, while
$L_\beta$ implements the scaling of the commuting
responses.
Since
$x'g_t^x+y'g_t^y\in\{-2,0,2\}$,
the entries of $K_t^{(\alpha)}$
are nonnegative if and only if
$|\alpha|\leq1/2$.
The diagonal and off-diagonal entries
of $L_\beta$ are, respectively,
\begin{equation}
\frac{2+(d^2-2)\beta}{d^2},
\qquad
\frac{2(1-\beta)}{d^2}.
\label{eq:commuting-kernel-entries}
\end{equation}
They are nonnegative exactly when
$-2/(d^2-2)\leq\beta\leq1$,
as already required by
Eq.~\eqref{eq:physical-parameter-region}.

Both elementary kernels have unit row
and column sums.
For $K_t^{(\alpha)}$, this follows
because the signs and their images
under $g_t$ each sum to zero.
For $L_\beta$, it follows because $h$
takes $d^2/2$ possible values.
Consequently, for every physical
$(\alpha,\beta)$ with $|\alpha|\leq1/2$,
the kernels in
Eq.~\eqref{eq:two-parameter-kernels}
are nonnegative and bistochastic:
\begin{equation}
\begin{aligned}
\sum_{\lambda'}
\Gamma_t^{(\alpha,\beta)}(\lambda'|\lambda)
&=1,\\
\sum_{\lambda}
\Gamma_t^{(\alpha,\beta)}(\lambda'|\lambda)
&=1.
\end{aligned}
\label{eq:general-kernel-normalization}
\end{equation}
In particular, they preserve the uniform
distribution:
$\Gamma_t^{(\alpha,\beta)}u_\Lambda=u_\Lambda$. This preservation of the uniform ontic distribution
mirrors the unitality of the corresponding quantum
transformations, since $u_\Lambda$ represents the
maximally mixed state. It also ensures that the
constant part of each preparation distribution
remains unchanged under the stochastic evolution.

Moreover, the signed permutations in
Eq.~\eqref{eq:ontic-signed-permutations}
satisfy
$g_I+g_A=g_{V_A}+g_{V_A^\dagger}=0$.
Equations~\eqref{eq:rotating-sector-kernel}
and~\eqref{eq:two-parameter-kernels}
therefore imply
\[
\Gamma_I^{(\alpha,\beta)}
+\Gamma_A^{(\alpha,\beta)}
=
\Gamma_{V_A}^{(\alpha,\beta)}
+\Gamma_{V_A^\dagger}^{(\alpha,\beta)}.
\]
Thus the kernels also preserve the
transformation identity in
Eq.~\eqref{eq:ontic-identities}.

A one-step transformed preparation
consists of a named preparation followed
by one transformation.
Its quantum state is $\Phi_t(\rho_s)$,
and its ontological representation is
$\Gamma_t\mu_s$.
A one-step preparation action relation
identifies this composite procedure with
a specified mixture of named preparations:
\begin{equation}
\Phi_t(\rho_s)
=
\sum_{s'}\pi_{s'}\rho_{s'},
\qquad
\pi_{s'}\geq0,
\quad
\sum_{s'}\pi_{s'}=1.
\label{eq:one-step-preparation-relation}
\end{equation}
An ontological model preserves this relation
when the same mixture represents the
transformed preparation:
\begin{equation}
\Gamma_t\mu_s
=
\sum_{s'}\pi_{s'}\mu_{s'}.
\label{eq:ontic-one-step-preparation}
\end{equation}

Similarly, a one-step effect action
relation identifies the pulled-back effect
$\Phi_t^*(E_{b|Q})$ with a specified linear
combination of named effects, where
$\Phi_t^*$ denotes the adjoint channel.
Preservation requires
$\xi_{b|Q}^{T}\Gamma_t$ to equal the
corresponding combination of response
functions.
These action relations are additional
compatibility requirements beyond the
separate linear identities defining $\NC$.

The preceding construction gives the
following sufficient condition for
noncontextuality.

\begin{lemma}
\label{lem:noncontextual-construction}
For every physical parameter pair $(\alpha,\beta)$
with $|\alpha|\leq1/2$, the distributions and
response functions in
Eq.~\eqref{eq:pm-ontological-model},
together with the kernels in
Eq.~\eqref{eq:two-parameter-kernels},
define a noncontextual model of the complete
behavior $p_{\alpha,\beta}$ defined in
Eq.~\eqref{eq:two-sector-behavior}.
\end{lemma}

\begin{proof}
Positivity, normalization, and preservation of the
specified operational identities have already been
established. It remains to verify that the model
reproduces the complete behavior $p_{\alpha,\beta}$.
For brevity, write
$\Phi_t=\Phi_t^{(\alpha,\beta)}$ and
$\Gamma_t=\Gamma_t^{(\alpha,\beta)}$.

For every nonidentity Pauli operator $P$, let
$\kappa_P=\alpha$ if $AP=-PA$ and
$\kappa_P=\beta$ if $AP=PA$.
The four ideal transformations leave the commuting
directions invariant and act as signed permutations
within each anticommuting pair. Thus we may write
$\tau_t(P)=\sigma P'$, where
$P'\in\mathcal P_n^\times$ and
$\sigma\in\{-1,+1\}$.
Since the Pauli sector is preserved,
$\kappa_{P'}=\kappa_P$.

Starting from $\rho_{P,a}=(I_d+aP)/d$, the ideal
transformation and the subsequent noise give
\[
\begin{aligned}
\tau_t(\rho_{P,a})
&=\frac{I_d+a\sigma P'}{d},\\
\Phi_t(\rho_{P,a})
&=\frac{I_d+a\sigma\kappa_P P'}{d}.
\end{aligned}
\]
Since $|\kappa_P|\leq1$, the resulting state is
the convex combination
\begin{equation}
\Phi_t(\rho_{P,a})
=\frac{1+\kappa_P}{2}\rho_{P',a\sigma}
+\frac{1-\kappa_P}{2}\rho_{P',-a\sigma}.
\label{eq:physical-one-step-preparation}
\end{equation}

At the ontological level, direct summation of the
factorized kernel in
Eq.~\eqref{eq:two-parameter-kernels} gives
\[
\sum_\lambda
\Gamma_t(\lambda'|\lambda)v_P(\lambda)
=
\kappa_P\sigma v_{P'}(\lambda').
\]
For the anticommuting directions, this follows
from the input moments of the rotating-sector
kernel and the preservation of $c$.
For the commuting directions, it follows from
the symmetry and character-scaling action of
the commuting-sector kernel.

Using this identity, bistochasticity, and the
preparation distributions in
Eq.~\eqref{eq:pm-ontological-model}, we obtain
\[
(\Gamma_t\mu_{P,a})(\lambda')
=
\frac1N
\left[1+a\kappa_P\sigma v_{P'}(\lambda')\right].
\]
Consequently, the transformed distribution has
the same mixture coefficients as the quantum state:
\begin{equation}
\Gamma_t\mu_{P,a}
=\frac{1+\kappa_P}{2}\mu_{P',a\sigma}
+\frac{1-\kappa_P}{2}\mu_{P',-a\sigma}.
\label{eq:one-step-preparation-action}
\end{equation}

Finally, applying the measurement response and
using the prepare-and-measure statistics in
Eq.~\eqref{eq:pm-probabilities} yields
\begin{equation}
\begin{aligned}
\xi_{b|Q}^{T}\Gamma_t\mu_{P,a}
&=\frac12\left[
1+ab\,\kappa_P\sigma\,\delta_{Q,P'}
\right]\\
&=p_{\alpha,\beta}(b|P,a,t,Q).
\end{aligned}
\label{eq:noisy-statistics-reproduced}
\end{equation}
This holds for every named preparation,
transformation, measurement, and outcome,
and therefore reproduces the complete behavior.
\end{proof}

The explicit realization constructed above has
$d^4/2$ ontic states. 
The same experiment can equivalently be described
by pulling the measurement effects back through
the adjoint noisy channel. Direct evaluation of
the constructed kernels shows that averaging the
measurement responses over the stochastic
transitions reproduces this effect action.
Thus the model also preserves the declared
one-step effect action relations, in addition
to the preparation action relations established
above.

\section{Exact Noncontextuality and Robustness}
\label{sec:exact-robustness}

The eight-event bound and the explicit
construction yield an exact criterion
for noncontextuality throughout the
physical two-parameter family.

\begin{theorem}
\label{thm:exact-noncontextuality}
Let $n\geq1$ and
$A\in\mathcal P_n^\times$.
For the corresponding PTM experiment,
every parameter pair $(\alpha,\beta)$
in the physical region defined by
Eq.~\eqref{eq:physical-parameter-region}
satisfies
\begin{equation}
p_{\alpha,\beta}^{(n,A)}\in\NC
\quad\Longleftrightarrow\quad
|\alpha|\leq\frac12.
\label{eq:exact-noncontextual-region}
\end{equation}
\end{theorem}

\begin{proof}
Suppose $p_{\alpha,\beta}\in\NC$.
Lemma~\ref{lem:eight-event-bound}
and the witness value in
Eq.~\eqref{eq:two-sector-eight-event-value}
give
\[
2\leq
F_{\mathcal E_8}
\bigl(p_{\alpha,\beta}\bigr)
=
4+4\alpha
\leq6.
\]
Therefore $|\alpha|\leq1/2$.

Conversely, for every physical parameter
pair with $|\alpha|\leq1/2$,
Lemma~\ref{lem:noncontextual-construction}
provides a noncontextual model of the
complete behavior $p_{\alpha,\beta}$.
This proves sufficiency.
\end{proof}

Within the physical parameter region,
noncontextuality is therefore determined
entirely by the magnitude of the
anticommuting-sector scaling.
Although the physical region depends
on the dimension, the criterion in
Eq.~\eqref{eq:exact-noncontextual-region}
is dimension independent.

The witness and the explicit construction play complementary
roles. As in Bell tests, violating a valid inequality excludes
the corresponding model, whereas nonviolation of a particular
inequality does not by itself establish that such a model exists.
Moreover, deriving a noncontextual bound does not guarantee
a quantum violation in a given task: the standard qubit
realization of the operational discriminability game saturates
the bound obtained in its minimal ontological
model~\cite{Ghoreishi2026OperationalDiscriminability}.
The importance of operationally admissible simulations is
also illustrated by hyperbit communication, where the proposed
general simulation of entanglement-assisted one-bit communication
with binary outputs fails when the receiver's postprocessing
must respect the available preparation
information~\cite{Scala2024Hyperbit}.
For the present PTM family, the witness excludes a noncontextual
model for every physical behavior with $|\alpha|>1/2$, while
Lemma~\ref{lem:noncontextual-construction} supplies such a model
of the complete behavior for every physical parameter pair
with $|\alpha|\leq1/2$. Together, these two results establish
the exact noncontextuality region within the specified family.

The same criterion holds when the model
is additionally required to preserve the
declared one-step preparation and effect
action relations of the corresponding
noisy channels.
The noncontextuality bound remains necessary,
and the construction in
Lemma~\ref{lem:noncontextual-construction}
already satisfies these additional
requirements.

We next evaluate the generalized robustness
of the complete two-parameter family.
For a CPTP map $\Psi$, define the
auxiliary behavior
\begin{equation}
\begin{aligned}
q_\Psi(b|P,a,t,Q)
=
\Tr\!\left[
E_{b|Q}\,
\Psi\!\left(\tau_t(\rho_{P,a})\right)
\right].
\end{aligned}
\label{eq:common-channel-noise-behavior}
\end{equation}
Applying the same channel after every
ideal transformation preserves the fixed
linear operational identities, so
$q_\Psi\in\mathcal B$.
In particular,
$q_{\operatorname{id}}=p_Q$.
The generalized robustness defined in
Eq.~\eqref{eq:generalized-robustness}
allows every auxiliary behavior in
$\mathcal B$, including those without
a quantum realization.

\begin{theorem}
\label{thm:generalized-robustness}
Let $n\geq1$ and
$A\in\mathcal P_n^\times$.
For every parameter pair $(\alpha,\beta)$
in the physical region defined by
Eq.~\eqref{eq:physical-parameter-region},
\begin{equation}
R_g(p_{\alpha,\beta})
=
\max\left\{0,\frac{2|\alpha|-1}{3}\right\}.
\label{eq:exact-generalized-robustness}
\end{equation}
When $|\alpha|>1/2$, the optimum is
attained using the common auxiliary
channel
\begin{equation}
\Psi_*=
\begin{cases}
\tau_A,&\alpha>1/2,\\
\operatorname{id},&\alpha<-1/2.
\end{cases}
\label{eq:optimal-auxiliary-channel}
\end{equation}
\end{theorem}

\begin{proof}
If $|\alpha|\leq1/2$,
Theorem~\ref{thm:exact-noncontextuality}
gives $p_{\alpha,\beta}\in\NC$,
and hence $R_g(p_{\alpha,\beta})=0$.

Suppose $|\alpha|>1/2$, and consider
any feasible mixture
\begin{equation}
f=
\frac{p_{\alpha,\beta}+rq}{1+r}
\in\NC,
\qquad
r\geq0,\quad q\in\mathcal B.
\label{eq:generalized-feasible-mixture}
\end{equation}
For $\alpha>1/2$, apply the bound
$F_{\mathcal E_8}(f)\leq6$.
For $\alpha<-1/2$, apply the equivalent
complementary-outcome bound
$8-F_{\mathcal E_8}(f)\leq6$.
In either case, the functional takes
the value $4+4|\alpha|$ on the reference
behavior, while its value on $q$ is
nonnegative because it is a sum of
probabilities.
Consequently, $6\geq (4+4|\alpha|)/(1+r)$, and hence
\begin{equation}
r\geq\frac{2|\alpha|-1}{3}.
\label{eq:generalized-lower-bound}
\end{equation}
To attain this bound, set
$r_*=(2|\alpha|-1)/3$ and
$\varepsilon=\operatorname{sgn}(\alpha)$.
The channel $\Psi_*$ in
Eq.~\eqref{eq:optimal-auxiliary-channel}
multiplies Pauli operators that anticommute with $A$
by $-\varepsilon$ and leaves those that commute with $A$
unchanged; equivalently, $\Psi_*=\Phi_{-\varepsilon,1}$.
The averaged channel
\begin{equation}
\Phi_*=
\frac{\Phi_{\alpha,\beta}+r_*\Psi_*}
     {1+r_*}
\label{eq:optimal-averaged-channel}
\end{equation}
is CPTP and belongs to the same
two-parameter family, with
$\alpha_*
=
\frac{\alpha-\varepsilon r_*}{1+r_*}
=\frac{\varepsilon}{2},
\beta_*
=
\frac{\beta+r_*}{1+r_*}$.
By linearity, the averaged channel generates the behavior
\begin{equation}
\frac{p_{\alpha,\beta}+r_*q_{\Psi_*}}{1+r_*}
=
p_{\alpha_*,\beta_*}.
\label{eq:optimal-generalized-target}
\end{equation}
Since $|\alpha_*|=1/2$, Theorem~\ref{thm:exact-noncontextuality} gives
$p_{\alpha_*,\beta_*}\in\mathcal N$.
Thus the mixture in Eq.~(48) attains the lower bound
in Eq.~(46), completing the proof.
\end{proof}

Thus an optimal auxiliary behavior can
always be generated by a common physical
channel.
The optimal target is realized by the
model in
Lemma~\ref{lem:noncontextual-construction},
evaluated at $(\alpha_*,\beta_*)$.
It therefore also preserves the declared
one-step preparation and effect action
relations of the averaged transformations
$\Phi_*\circ\tau_t$.

\begin{figure*}[t]
    \centering
    \includegraphics[width=\textwidth]
    {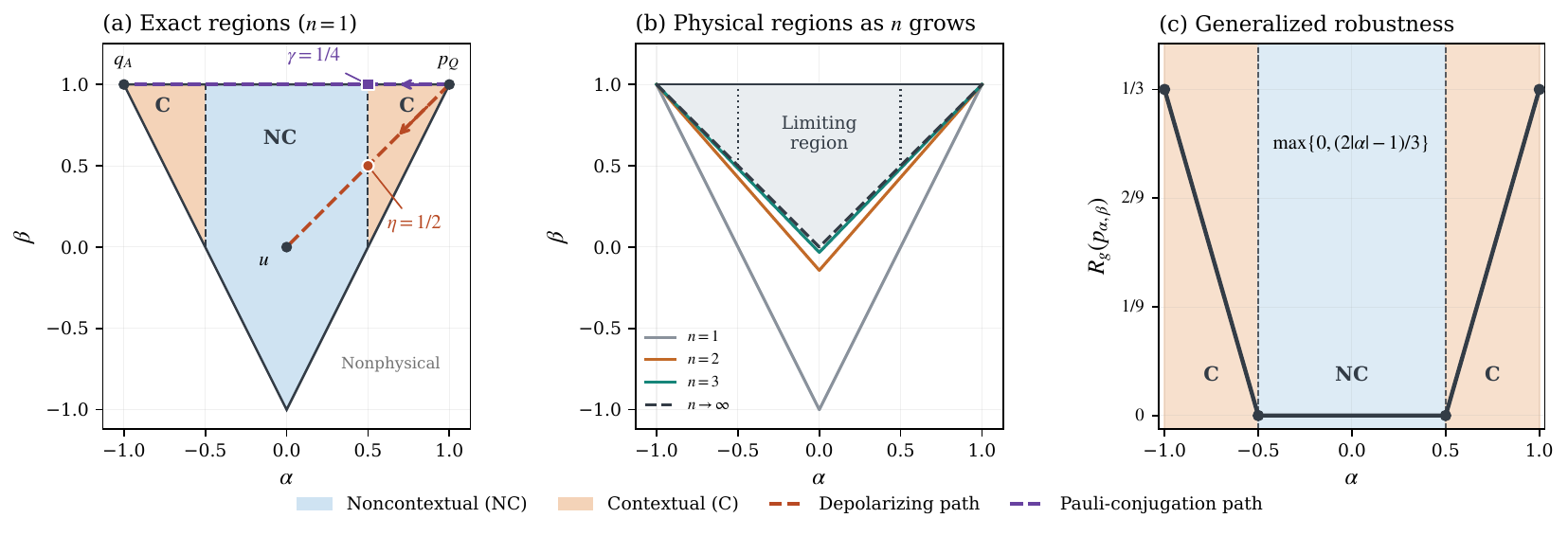}
    \caption{
    Geometric characterization of transformation
    contextuality in the two-parameter Pauli family.
    (a) Physical, contextual (C), and noncontextual
    (NC) regions for $n=1$, together with the
    depolarizing and Pauli-conjugation noise paths.
    The first noncontextual points correspond to
    $\eta=1/2$ and $\gamma=1/4$, respectively.
    (b) Physical parameter regions for increasing
    $n$, converging to the limiting triangle
    $|\alpha|\leq\beta\leq1$.
    (c) Exact generalized robustness
    $R_g(p_{\alpha,\beta})
    =\max\{0,(2|\alpha|-1)/3\}$,
    which is independent of $\beta$ and $n$
    throughout the physical parameter region.
    }
    \label{fig:pauli-robustness-geometry}
\end{figure*}

Figure~\ref{fig:pauli-robustness-geometry}
illustrates the geometric implications
of Theorems~\ref{thm:exact-noncontextuality}
and~\ref{thm:generalized-robustness}.
While the physical parameter region depends
on the dimension, the noncontextuality
criterion $|\alpha|\leq1/2$ and the formula
for the generalized robustness are dimension
independent.

An additional geometric consequence is
that the noncontextual region occupies
exactly three quarters of the physical
parameter region for every $n$.
The remaining quarter corresponds to
contextual behaviors.
These proportions refer to uniform area
measure within the specified two-parameter
family.
As $n$ increases, the physical region
converges to the limiting triangle
$|\alpha|\leq\beta\leq1$.

The general results apply directly to
global depolarizing noise.
For $0\leq\eta\leq1$, let
\begin{equation}
\begin{aligned}
\mathcal D_\eta(O)
&=(1-\eta)O+\eta\Tr(O)\frac{I_d}{d},\\
\Phi_t^{(\eta)}
&=\mathcal D_\eta\circ\tau_t.
\end{aligned}
\label{eq:noisy-transformations}
\end{equation}
Since
$\mathcal D_\eta=\Phi_{1-\eta,\,1-\eta}$,
the complete noisy behavior is
\begin{equation}
p_\eta
=
(1-\eta)p_Q+\eta u
=
p_{1-\eta,\,1-\eta},
\label{eq:noisy-ptm-behavior}
\end{equation}
where $u(b|P,a,t,Q)=1/2$ is the uniform behavior for the
two outcomes $b=\pm1$ of each Pauli measurement. The following corollary can then be obtained from Theorem \ref{thm:exact-noncontextuality}. 

\begin{corollary}
\label{cor:generalized-robustness-noisy-family}
For every $n\geq1$ and fixed $A\in\mathcal P_n^\times$,
the minimum global depolarizing noise strength required
to make the ideal PTM behavior $p_Q$ noncontextual is
\begin{equation}
\eta_{\mathrm{dep}}=\frac12.
\label{eq:exact-depolarizing-threshold}
\end{equation}
\end{corollary}

\begin{proof}
For $0\leq\eta\leq1$, we have
$p_\eta=p_{1-\eta,1-\eta}$.
Theorem~\ref{thm:exact-noncontextuality} therefore
gives $p_\eta\in\mathcal N$ if and only if
$1-\eta\leq1/2$, equivalently $\eta\geq1/2$.
\end{proof}

For the same depolarized family,
Theorem~\ref{thm:generalized-robustness} gives,
for $0\leq\eta\leq1$,
\begin{equation}
R_g(p_\eta)
=
\max\left\{0,\frac{1-2\eta}{3}\right\}.
\label{eq:generalized-robustness-curve}
\end{equation}
For $\eta<1/2$, this optimum is attained using
the auxiliary behavior generated by the common
Pauli-conjugation channel $\tau_A$.

Writing $q_A:=q_{\tau_A}$, the corresponding
optimal mixing probability is
\begin{equation}
\gamma_\eta
=
\frac{R_g(p_\eta)}{1+R_g(p_\eta)}
=
\max\left\{0,
\frac{1-2\eta}{4-2\eta}
\right\}.
\label{eq:depolarizing-optimal-mixing-probability}
\end{equation}
The noncontextual mixture
$(1-\gamma_\eta)p_\eta+\gamma_\eta q_A$
is physically generated by the averaged
transformations
\begin{equation}
\left[
(1-\gamma_\eta)\mathcal D_\eta
+\gamma_\eta\tau_A
\right]\circ\tau_t.
\label{eq:noisy-family-physical-mixture}
\end{equation}
Thus the mixing is between depolarization
and Pauli conjugation after each ideal
transformation.
For $\eta\geq1/2$, the reference behavior
is already noncontextual and
$\gamma_\eta=0$.


\section{Single-Qubit Stabilizer Example}
\label{sec:single-qubit-example}

Setting $n=1$ and $A=Z$ recovers the
six eigenstate preparations of $X,Y,Z$
and the three corresponding binary
Pauli measurements.
The quarter-turn unitary becomes
\begin{equation}
V_Z=e^{-i\pi Z/4}=e^{-i\pi/4}S,
\qquad
S=\operatorname{diag}(1,i).
\label{eq:single-qubit-phase-gate}
\end{equation}
The global phase cancels in conjugation,
so the four ideal transformation channels
are generated by $I_2,Z,S,S^{-1}$.

This is the single-qubit stabilizer fragment
analyzed by Schmid et al.~\cite{Schmid2026},
who applied their general PTM framework
to derive a noise-robust noncontextuality
inequality for this experiment.
The additional results established here
for this fragment are its exact
noncontextuality boundary throughout the
physical two-parameter noise family,
a closed-form expression for its generalized
robustness against arbitrary admissible
behavior noise, and a common physical
channel attaining the optimum.
Explicit models certify the noncontextual
region and preserve the declared one-step
preparation and effect action relations.
These conclusions follow from the
arbitrary-$n$ characterization and
construction established above.

In Bloch coordinates
$r_P=\Tr(P\rho)$, with $P\in\{X,Y,Z\}$,
the noise channel acts as
\begin{equation}
(r_X,r_Y,r_Z)
\longmapsto
(\alpha r_X,\alpha r_Y,\beta r_Z).
\label{eq:single-qubit-bloch-action}
\end{equation}
Thus $\alpha$ scales the two equatorial
components, while $\beta$ scales the
$Z$ component.
Within the physical parameter region,
Theorem~\ref{thm:exact-noncontextuality}
gives the exact condition
$|\alpha|\leq1/2$ for noncontextuality
of the complete PTM behavior.

Depolarizing noise follows the line
$\alpha=\beta=1-\eta$.
By
Corollary~\ref{cor:generalized-robustness-noisy-family},
its noncontextuality threshold is
$\eta=1/2$, corresponding to the point
$(\alpha,\beta)=(1/2,1/2)$.

For the ideal behavior $p_Q=p_{1,1}$,
Theorem~\ref{thm:generalized-robustness}
gives $R_g(p_Q)=1/3$.
The corresponding optimal mixing
probability is $1/4$, attained using
the common phase-flip channel
$\tau_Z(\rho)=Z\rho Z$.
The resulting averaged channel is
\begin{equation}
\Phi_*=
\frac34\operatorname{id}
+\frac14\tau_Z.
\label{eq:single-qubit-optimal-noise}
\end{equation}
Applied after each ideal transformation,
it generates an optimal noncontextual
behavior.
Its parameters are
$(\alpha,\beta)=(1/2,1)$:
the equatorial components are reduced
by one half, while the $Z$ component
is preserved.
The depolarizing and optimal phase-flip
mixtures therefore reach different
points of the same noncontextual boundary. 

For this single-qubit specialization, the ontic space in
Eq.~\eqref{eq:general-ontic-space} can be identified with $\Lambda=\{-1,+1\}^3$
by setting $z=(-1)^h$.
Writing $\lambda=(x,y,z)$, the Pauli value functions become
$v_X(\lambda)=x$, $v_Y(\lambda)=y$, and $v_Z(\lambda)=z$.

The preparation distributions and
measurement responses remain those of
Eq.~\eqref{eq:pm-ontological-model},
with $N=8$, while the stochastic kernels
in Eq.~\eqref{eq:two-parameter-kernels}
reduce to
\begin{equation}
\begin{aligned}
\Gamma_t^{(\alpha,\beta)}
(\lambda'|\lambda)
={}&
\frac18(1+\beta z'z)\\
&\times
\left[
1+\alpha\left(x'g_t^x+y'g_t^y\right)
\right],
\end{aligned}
\label{eq:single-qubit-noise-kernels}
\end{equation}
where $(g_t^x,g_t^y)$ is the signed
permutation of $(x,y)$ defined in
Eq.~\eqref{eq:ontic-signed-permutations}.
For physical parameters satisfying $|\alpha|\leq1/2$,
the construction in Sec.~\ref{sec:noncontextual-construction} ensures that these kernels
reproduce the complete PTM behavior and preserve the declared
one-step preparation and effect action relations.

In particular, the depolarizing threshold
and the optimal phase-flip mixture are
realized within this same eight-state
family, using identical preparation
distributions and measurement responses.

\section{Conclusion}
\label{sec:conclusion}

We have determined the exact noncontextuality
boundary and generalized robustness for a
family of Pauli-generated PTM experiments
on an arbitrary number of qubits.
Throughout the physical parameter region,
the complete behavior $p_{\alpha,\beta}$
is noncontextual precisely when
$|\alpha|\leq1/2$, and its generalized
robustness is
$R_g(p_{\alpha,\beta})
=\max\{0,(2|\alpha|-1)/3\}$.
Within this family, both quantities are
controlled by the magnitude of the scaling
of the anticommuting Pauli components.
The criterion and robustness formula are
independent of the number of qubits,
while the physical parameter region
depends on the dimension.

Exactness follows by matching an analytic
eight-event bound with a single family
of explicit stochastic models reproducing
the complete behaviors.
The models also preserve the declared
one-step preparation and effect action
relations of the corresponding noisy channels.
Consequently, the noncontextuality boundary
and the optimal robustness values remain
attainable under these additional
compatibility requirements.

The generalized-robustness optimum, defined
over all admissible auxiliary behaviors,
is attained by a common physical auxiliary
channel applied after each ideal
transformation.
For the ideal experiments, the exact
global depolarizing threshold is $1/2$,
and the generalized robustness is $1/3$,
corresponding to an optimal noise mixing
probability of $1/4$.
For the single-qubit specialization with
$A=Z$, the optimal auxiliary channel is
a phase flip, and the construction
reduces to an eight-state model.
The optimal mixture preserves the
commuting Pauli components while reducing
the anticommuting components to the
noncontextual boundary.

Our analysis concerns the specified
Pauli preparations and individual binary
measurements, a fixed Pauli generator,
and a single transformation stage.
Natural extensions include less symmetric
noise, larger transformation sets,
and successive transformation stages.
Determining how the additional operational
and composition relations affect the exact
boundary and optimal physical noise
provides a direction for further work.


\section*{Acknowledgements}
S.A.G. acknowledges support from the Štefan Schwarz
Support Fund and from projects VEGA 2/0164/25 (QUAS)
and APVV-24-0661 (PENQFORM).

\appendix
\section{Proof of the Noncontextual Bound}
\label{app:noncontextual-bound}

We prove Lemma~\ref{lem:eight-event-bound}
for the general Pauli-generated experiment.
Let $p\in\NC$, and let $B,C$ be the Pauli
observables used to define $\mathcal E_8$
in Eq.~\eqref{eq:eight-events}.
We first use discrete ontic-state notation
and then explain the extension to general
measurable ontic spaces.

The preparation equivalence gives a common
normalized distribution
\begin{equation}
\mu_*(\lambda)=
\frac{\mu_{B,+}(\lambda)+\mu_{B,-}(\lambda)}{2}
=
\frac{\mu_{C,+}(\lambda)+\mu_{C,-}(\lambda)}{2}.
\label{eq:app-common-preparation}
\end{equation}
For $P\in\{B,C\}$ and
$\mu_*(\lambda)>0$, define
\begin{equation}
f_P(\lambda)
=
\frac{
\mu_{P,+}(\lambda)-\mu_{P,-}(\lambda)
}{
2\mu_*(\lambda)
}.
\label{eq:app-preparation-bias-definitions}
\end{equation}
Where $\mu_*(\lambda)=0$, all four
preparation distributions vanish, and
we set $f_P(\lambda)=0$.
Consequently,
\begin{equation}
\mu_{P,\pm}(\lambda)
=
\mu_*(\lambda)\bigl[1\pm f_P(\lambda)\bigr],
\qquad
|f_P(\lambda)|\leq1.
\label{eq:app-preparation-parametrization}
\end{equation}
This parametrization follows directly
from the preparation equivalence and
nonnegativity.

For $Q\in\{B,C\}$, define the response bias
\begin{equation}
r_Q(\lambda')
=
\xi_{+|Q}(\lambda')
-
\xi_{-|Q}(\lambda').
\label{eq:app-response-bias-definition}
\end{equation}
Nonnegativity and normalization of the
binary response functions imply
\begin{equation}
\xi_{b|Q}(\lambda')
=
\frac12\bigl[1+b\,r_Q(\lambda')\bigr],
\qquad
|r_Q(\lambda')|\leq1.
\label{eq:app-response-parametrization}
\end{equation}
Thus arbitrary probabilistic responses
are included.

Each transformation is represented by
a stochastic kernel satisfying
\begin{equation}
\Gamma_t(\lambda'|\lambda)\geq0,
\qquad
\sum_{\lambda'}
\Gamma_t(\lambda'|\lambda)=1.
\label{eq:app-stochasticity}
\end{equation}
The transformation equivalence requires
\begin{equation}
\Gamma_I+\Gamma_A
=
\Gamma_{V_A}+\Gamma_{V_A^\dagger}.
\label{eq:app-transformation-identity}
\end{equation}
Introduce the common kernel sum and
the two kernel differences
\begin{equation}
\begin{aligned}
H
&=\Gamma_I+\Gamma_A
 =\Gamma_{V_A}+\Gamma_{V_A^\dagger},\\
\Delta_0
&=\Gamma_I-\Gamma_A,\\
\Delta_1
&=\Gamma_{V_A}-\Gamma_{V_A^\dagger}.
\end{aligned}
\label{eq:app-kernel-definitions}
\end{equation}
Nonnegativity gives the pointwise bounds
\begin{equation}
|\Delta_j(\lambda'|\lambda)|
\leq H(\lambda'|\lambda),
\qquad j\in\{0,1\},
\label{eq:app-kernel-bounds}
\end{equation}
while stochastic normalization implies
\begin{equation}
\begin{aligned}
\sum_{\lambda'}H(\lambda'|\lambda)&=2,\\
\sum_{\lambda'}\Delta_j(\lambda'|\lambda)&=0,
\qquad j\in\{0,1\}.
\end{aligned}
\label{eq:app-kernel-normalization}
\end{equation}

For the preparations and measurements
entering $\mathcal E_8$, the event
probabilities can therefore be written as
\begin{equation}
\begin{aligned}
p(b|P,a,t,Q)
={}&\frac12
\sum_{\lambda,\lambda'}
\mu_*(\lambda)\Gamma_t(\lambda'|\lambda)\\
&\times
\bigl[1+a f_P(\lambda)\bigr]
\bigl[1+b r_Q(\lambda')\bigr].
\end{aligned}
\label{eq:app-general-event}
\end{equation}
Substitution into the eight-event
functional gives
\begin{equation}
\begin{aligned}
F_{\mathcal E_8}(p)
={}&
\frac12\sum_{\lambda,\lambda'}
\mu_*(\lambda)\\
&\times\Big[
4H+\Delta_0(f_B+f_C)\\
&\qquad
+\Delta_1(f_C-f_B)\\
&\qquad
+\Delta_0(f_Br_B+f_Cr_C)\\
&\qquad
+\Delta_1(f_Br_C-f_Cr_B)
\Big].
\end{aligned}
\label{eq:app-functional-expansion}
\end{equation}
Here the kernel arguments are
$(\lambda'|\lambda)$, the preparation
biases are evaluated at $\lambda$,
and the response biases at $\lambda'$.
The terms containing only response
biases have already cancelled because
they are proportional to
\[
(r_B+r_C)
\bigl(
\Gamma_I+\Gamma_A
-\Gamma_{V_A}-\Gamma_{V_A^\dagger}
\bigr)=0.
\]

The term $4H$ in
Eq.~\eqref{eq:app-functional-expansion}
contributes $4$, using
Eq.~\eqref{eq:app-kernel-normalization}
and $\sum_\lambda\mu_*(\lambda)=1$.
The terms containing only preparation
biases vanish: these biases depend
only on $\lambda$, whereas each
$\Delta_j$ has zero column sums.
It follows that
\begin{equation}
\begin{aligned}
F_{\mathcal E_8}(p)-4
={}&
\frac12\sum_{\lambda,\lambda'}
\mu_*(\lambda)\\
&\times\Big[
\Delta_0(f_Br_B+f_Cr_C)\\
&\qquad
+\Delta_1(f_Br_C-f_Cr_B)
\Big].
\end{aligned}
\label{eq:app-simplified-functional}
\end{equation}

The elementary inequality
\begin{equation}
|f_Br_B+f_Cr_C|
+
|f_Br_C-f_Cr_B|
\leq2
\label{eq:app-elementary-inequality}
\end{equation}
holds whenever
$f_B,f_C,r_B,r_C\in[-1,1]$.
To see this, fix $r_B,r_C$.
The left-hand side is convex in
$(f_B,f_C)$, so its maximum over
$[-1,1]^2$ is attained at a vertex.
At every vertex it equals
\[
|r_B+r_C|+|r_B-r_C|
=
2\max\{|r_B|,|r_C|\}
\leq2.
\]

Taking the absolute value of
Eq.~\eqref{eq:app-simplified-functional}
and applying
Eqs.~\eqref{eq:app-kernel-bounds}
and \eqref{eq:app-elementary-inequality}
therefore yields
\begin{equation}
\begin{aligned}
\left|
F_{\mathcal E_8}(p)-4
\right|
&\leq
\sum_{\lambda,\lambda'}
\mu_*(\lambda)H(\lambda'|\lambda)\\
&=
2\sum_\lambda\mu_*(\lambda)
=2.
\end{aligned}
\label{eq:app-centered-functional-bound}
\end{equation}
Hence
\begin{equation}
2
\leq
F_{\mathcal E_8}(p)
\leq
6.
\label{eq:app-final-noncontextual-bound}
\end{equation}

The proof extends to arbitrary measurable ontic spaces.
Define the preparation biases by
$f_P=d\mu_{P,+}/d\mu_*-1$ and introduce the joint measures
\[
J_t(d\lambda,d\lambda')
=\mu_*(d\lambda)\Gamma_t(d\lambda'|\lambda).
\]
Preparation equivalence ensures $|f_P|\leq 1$
almost everywhere, while transformation equivalence
implies
\[
\nu:=J_I+J_A=J_{V_A}+J_{V_A^\dagger}.
\]
The Radon--Nikodym derivatives
\[
h_0=\frac{d(J_I-J_A)}{d\nu},
\qquad
h_1=\frac{d(J_{V_A}-J_{V_A^\dagger})}{d\nu}
\]
satisfy $|h_j|\leq 1$ almost everywhere.
Since each $J_t$ has first marginal $\mu_*$,
the same cancellations as in the discrete case yield
\[
\begin{aligned}
F_{\mathcal E_8}(p)-4
=\frac12\int_{\Lambda\times\Lambda}
\Big[&
h_0(f_Br_B+f_Cr_C)\\
&+h_1(f_Br_C-f_Cr_B)
\Big]\,d\nu.
\end{aligned}
\]
Applying the elementary inequality (A14) and using
$\nu(\Lambda\times\Lambda)=2$, we obtain
\[
|F_{\mathcal E_8}(p)-4|
\leq \frac12\int_{\Lambda\times\Lambda}2\,d\nu
=2.
\]
Thus the same noncontextual bound holds independently
of the choice of ontic space.

The proof is independent of $n$ and
of the cardinality of the ontic space.
It uses the common preparation mixture,
normalized response functions, stochastic
kernels, and the transformation identity.
Neither bistochasticity nor the additional
one-step action relations are required.
\hfill$\square$

\bibliography{Bibliography}
\end{document}